\PassOptionsToPackage{dvipsnames}{xcolor}
\PassOptionsToPackage{oneside}{geometry}
\documentclass[twocolumn]{aastex702}
\shorttitle{}
\shortauthors{Vijaykumar et al.}
\graphicspath{{figures/}}

\usepackage{lipsum}
\usepackage{physics}
\usepackage{multirow, makecell}
\usepackage{xspace}
\usepackage{natbib}
\usepackage{fontawesome5}
\usepackage{wrapfig}
\usepackage[figuresright]{rotating}
\usepackage{subcaption}
\usepackage{booktabs}
\usepackage{siunitx}

\usepackage[hang,flushmargin]{footmisc}

\usepackage{styles/todo_notes}
\usepackage{styles/abbreviations}

\makeatletter
\renewcommand{\unit}[1]{%
    \,\mathrm{#1}\checknextarg}
\newcommand{\checknextarg}{\@ifnextchar\bgroup{\gobblenextarg}{}}
\newcommand{\gobblenextarg}[1]{\,\mathrm{#1}\@ifnextchar\bgroup{\gobblenextarg}{}}
\makeatother

\newif\ifstartedinmathmode
\newcommand{\msun}{%
  \relax\ifmmode\startedinmathmodetrue\else\startedinmathmodefalse\fi
  {\ifstartedinmathmode\unit{\Msun}\else$\unit{\Msun}$\fi}\xspace%
}

\newif\ifstartedinmathmode
\newcommand{\rsun}{%
  \relax\ifmmode\startedinmathmodetrue\else\startedinmathmodefalse\fi
  {\ifstartedinmathmode\unit{R_{\odot}}\else$\unit{R_{\odot}}$\fi}\xspace%
}

\begin{document}

\title{Seen and Heard: The intrinsic populations of \gaia and LIGO-Virgo-KAGRA black holes}

\newcommand{\UChicago}{\affiliation{Department of Physics, The University of Chicago, 5640 South Ellis Avenue, Chicago, Illinois 60637, USA}}

\newcommand{\cca}{\affiliation{Center for Computational Astrophysics, Flatiron Institute, 162 Fifth Ave, New York, NY, 10010, USA}}
\newcommand{\cmu}{\affiliation{McWilliams Center for Cosmology and Astrophysics, Department of Physics, Carnegie Mellon University, Pittsburgh, PA 15213, USA}}
\newcommand{\arizona}{\affiliation{University of Arizona, Department of Astronomy \& Steward Observatory, 933 N. Cherry Ave., Tucson, AZ 85721, USA}}
\newcommand{\UW}{\affiliation{Department of Astronomy, University of Washington, Seattle, WA, 98195}}
\newcommand{\Adler}{\affiliation{The Adler Planetarium, 1300 South DuSable Lake Shore Drive, Chicago, IL, 60605, USA}}
\newcommand{\OSU}{\affiliation{Department of Astronomy, The Ohio State University, Columbus, OH 43210, USA}}
\newcommand{\UNC}{\affiliation{Department of Physics and Astronomy, University of North Carolina at Chapel Hill, 120 E. Cameron Ave, Chapel Hill, NC, 27514, USA}}
\newcommand{\KICP}{\affiliation{Kavli Institute for Cosmological Physics, The University of Chicago, 5640 South Ellis Avenue, Chicago, IL 60637, USA}}
\newcommand{\DSI}{\affiliation{Data Science Institute, The University of Chicago, 5460 S University Ave, Chicago, IL 60615, USA}}
\newcommand{\CITA}{\affiliation{Canadian Institute for Theoretical Astrophysics, University of Toronto, 60 St. George Street, Toronto, ON M5S 3H8}}

\author[0000-0002-4103-0666]{Aditya Vijaykumar}
\KICP{}
\DSI{}
\email{avijaykumar@uchicago.edu}

\author[0000-0001-5228-6598]{Katelyn Breivik}
\cmu{}
\email{kbreivik@andrew.cmu.edu}

\author[0000-0002-6121-0285]{Amanda M. Farah}
\CITA{}
\email{afarah@cita.utoronto.ca}

\author[0000-0002-1980-5293]{Maya Fishbach}
\CITA{}
\email{fishbach@cita.utoronto.ca}

\author[0000-0001-6147-5761]{Tom Wagg}
\cca{}
\email{tomjwagg@gmail.com}

\author[0000-0002-0147-0835]{Michael Zevin} 
\Adler
\email{mzevin@adlerplanetarium.org}

\author[0009-0000-8189-9887]{Duncan~B.~Maclean}
\UNC{}
\email{dmaclean@unc.edu}

\author[0000-0003-4175-8881]{Carl~L.~Rodriguez}
\UNC{}
\email{carl.rodriguez@unc.edu}

\author[0000-0001-9295-5119]{Soumendra~Kishore~Roy}
\CITA{}
\email{sroy@cita.utoronto.ca}

\author[0000-0002-0175-5064]{Daniel~E.~Holz}
\UChicago{}
\KICP{}
\email{holz@uchicago.edu}

\correspondingauthor{Aditya Vijaykumar}
\email{avijaykumar@uchicago.edu}

\begin{abstract}
\gaia DR4 has revealed a catalog of black holes in binaries with luminous companions. We infer the mass, period, and eccentricity distributions of astrometrically detected black holes using a hierarchical Bayesian analysis correcting for \gaia selection effects. We find that \gaia black hole binaries favor longer orbital periods than a flat-in-log period distribution, as well as a uniform eccentricity distribution. 
We compare the mass distribution of \gaia black holes with the black holes detected in binary mergers by the LIGO-Virgo-KAGRA detector network. Despite their different binary evolution histories, we find a striking similarity between the two mass distributions, which display a global maximum around black hole masses of $10\,\msun$ and a tentative secondary maximum around $30\,\msun$.
Our findings suggest that \gaia and LVK's black hole masses are {predominantly shaped by stellar interior physics, metallicity, and/or core-collapse physics}, with binary processes {and hierarchical mergers} only affecting the mass {distribution} marginally.

\end{abstract}

\section{Introduction}
    The last decade has seen a renaissance in the detection of stellar-mass black holes (BHs), both extragalactic with LIGO-Virgo-KAGRA~\citep[LVK;][]{2015CQGra..32g4001L,2015CQGra..32b4001A,2021PTEP.2021eA101A,Abbott+2019_GWTC1, Abbott+2020_GWTC2, Abbott+2023:2023PhRvX..13d1039A_GWTC3, Abac+2025:2025ApJ...995L..18A_GWTC4, 2026arXiv260527225T} as well as within the Milky Way with the \textit{\gaia} satellite~\citep{GaiaCollaboration+2016,El-Badry+2023:2023MNRAS.518.1057E_GaiaBH1, El-Badry+2023:2023MNRAS.521.4323E_GaiaBH2, Chakrabarti+2023:2023AJ....166....6C, Tanikawa+2023:2023ApJ...946...79T, gaiaCollaboration+2024:2024AA...686L...2G_GaiaBH3, gaiaBHDR4}. With ${\sim}300$ binary BHs (BBHs), the population of extragalactic BHs has become clearer in recent years~\citep{2026arXiv260527226T}. The fourth \gaia data release (DR4) has revealed at least 27 confident BHs in orbits with luminous companions~\citep{gaiaBHDR4,elbadry2026magneticwhitedwarfmerger}, providing an opportunity to understand the population properties of Milky Way BHs in binary systems.

    Both samples are expected to host BHs that predominantly form from stellar collapse. However, their progenitors may undergo different evolutionary processes, with distinct binary interactions and/or stellar dynamics altering their path to their observed states.
    Gravitational-wave (GW) merger progenitors often need to go through multiple phases of mass transfer, which may be unstable and lead to common-envelope events \citep[e.g.,][]{Broekgaarden+2022, vanSon+2022:2022ApJ...940..184V}. These various evolutionary processes imprint themselves on the mass distribution of the BHs found in these binaries. For example, significant mass transfer can alter the resulting core masses of progenitor stars and, thus, the final compact object masses. In the case of mass ratio reversal, the initially less-massive star accretes enough mass to become the more-massive compact object, which can result in features in the BH mass distribution \citep[e.g.,][]{Chen+2026:2026ApJ..1009..162C, Maclean+2026:2026arXiv260628506M}.
    
    These imprints are not limited to the mass distribution: the eccentricities of \gaia BHs may hold imprints of the supernova natal kicks that they received and the mass lost during the explosion \citep[e.g.,][]{Mapelli+2026:2026A&A...713A..58M}, while the orbital periods may hold information about whether the system went through a common envelope, stable mass transfer, or no mass transfer at all \citep[e.g.,][]{Breivik+2017:2017ApJ...850L..13B,Yamaguchi+2018:2018ApJ...861...21Y, Shikauchi+2022:2022ApJ...928...13S, Chawla+2022:2022ApJ...931..107C, Wagg+2026:underworldI}. Dynamically formed \gaia BHs lead to significantly different orbital period and eccentricity outcomes that are driven by encounters with a third body in a dense environment and produce binaries with orbital parameters that are similar to Gaia BH1, BH2, and BH3 \citep[e.g.][]{Rastello+2023:2023MNRAS.526..740R,Tanikawa+2024:2024MNRAS.527.4031T,DiCarlo+2024:2024ApJ...965...22D,2024A&A...688L...2M,MarinPina+2026:2026A&A...712A.161M, MarinPina+2026:2026arXiv261018601M, Fantoccoli+2025:2025MNRAS.538..243F, Schiebelbein-Zwack+2026:2026ApJ..1011..153S}. Thus, calculating the population properties can shed light on the evolutionary histories through which these populations proceed. 

    In particular, comparing the BH population properties of \gaia{} BHs and LVK BHs highlights both their shared and divergent astrophysical evolution. For example, \citet{Fishbach+2022:2022ApJ...929L..26F} carried out an analysis comparing the masses and spins of BHs discovered via X-rays to those discovered via GWs, finding that they exhibit significantly different spin distributions. \citet{2022ApJ...938L..19G} proposed an explanation for their discrepant spin distributions in terms of their complementary evolutionary histories: the stellar progenitors to BHs found in X-ray binaries are likely to have undergone earlier mass transfer that spun up their cores compared to progenitors of BHs in GW binaries.
    
    Similarly, \citet{Fishbach+2026:2026Ap&SS.371...36F} showed that the relative abundance of BHs with masses $\lesssim 5\,\Msun$ in GW systems is significantly higher than the relative abundance of BHs in the same mass range discovered by \gaia, albeit with the small sample of \gaia BHs prior to DR4. In this case, \gaia's selection is dominated by the orbital period rather than the compact object mass, where \gaia preferentially characterizes binaries with wider orbits that cannot survive strong compact object natal kicks. The dearth of lower-mass BHs could thus be explained by these objects receiving larger SN natal kicks than BHs with larger masses.
 Other works comparing NS and BH populations found in different systems in order to inform common or distinct astrophysical processes in their evolutionary histories include~\cite{2023ApJ...946....4L,2023ApJ...954..212S,2026ApJ...998L..14S,2026arXiv261000454S}. 

Here we infer the properties of the \textit{intrinsic} population of \textit{\gaia} BHs, accounting for and removing selection biases in a hierarchical Bayesian inference. We also compare them to the inferred population of extragalactic BBHs detected in GWs, finding striking similarities. We discuss our statistical framework and population model in Section~\ref{sec:methods} and our results in Section~\ref{sec:results}. We discuss the theoretical implications of our population model in Section~\ref{sec:discussion} and finish with our conclusions in Section~\ref{sec:conclusion}.

\section{Data and Methods}
\label{sec:methods}

\subsection{Statistical Framework}
We employ a hierarchical Bayesian analysis framework \citep{2004AIPC..735..195L} which is commonly used to infer intrinsic population properties of merging compact objects observed in GWs by the LVK \citep[e.g.][]{2026arXiv260527226T}, and has recently started being applied to \gaia compact object binary populations \citep{2026arXiv260935999Y, 2026arXiv261000454S}.
For a detailed treatment of this method, see, e.g., \citet{2019MNRAS.486.1086M,2019PASA...36...10T,2024ApJ...962..169E}.

For a population $\pi(\theta|\Lambda)$ of \gaia BH binaries with parameters $\theta = (m_\mathrm{BH}, P, e)$ and hyperparameters that describe the population $\Lambda$, and $N_\mathrm{det}$ detected binaries with data $\{d_i\}$, the likelihood with the total number of systems $N$ marginalized over a $1/N$ prior is \citep{2019MNRAS.486.1086M}
\begin{equation}
    \mathcal{L}(\{d_i\}|\Lambda) \propto \prod_{i=1}^{N_\mathrm{det}} \frac{\int p(d_i|\theta)\, \pi(\theta|\Lambda)\, \dd\theta}{P(D|\Lambda)},
    \label{eq:likelihood}
\end{equation}
where $P(D|\Lambda)$ is the fraction of the population that would be detected (Section~\ref{sec:selection}). Additional details on likelihood evaluation can be found in Appendix~\ref{app:likelihood}.

\subsection{Population Model}
We {simultaneously} model the orbital period, eccentricity, and BH mass distribution using parametric forms constructed from mixtures of power laws and Gaussian distributions.

For the mass distribution, we fit a \textsc{Power-Law + 2 Peak} model motivated by LVK fits to the BH mass distribution:

\begin{equation}
    p(m_\mathrm{BH}|\Lambda_m) \propto S(m_\mathrm{BH}) \big[(1-\lambda)\, \mathcal{P} + \lambda\lambda_1 \mathcal{N}_1 + \lambda(1-\lambda_1) \mathcal{N}_2\big]
    \label{eq:mass}
\end{equation}
Here $\mathcal{P} \propto m_\mathrm{BH}^{-\alpha}$ is a power law above $m_\mathrm{min}$, $\mathcal{N}_1$ and $\mathcal{N}_2$ are Gaussians with means $\mu_1 < 20\,\Msun < \mu_2$ and widths $\sigma_1$ and $\sigma_2$, $S$ smoothly switches on the distribution in the range $[m_\mathrm{min}, m_\mathrm{min}+\delta_m]$ \citep{Talbot+2018:2018ApJ...856..173T}, $\lambda$ is the fraction of the population in either Gaussian, and $\lambda_1$ is the fraction of $\lambda$ in the lower-mass Gaussian. The model is defined and normalized over the range $[m_\mathrm{min}, m_\mathrm{max}]$.
We refer to this mass model as $\mathrm{PL2P}(m_\mathrm{BH} |\Lambda_m)$. 
We obtain similar results when using a single Gaussian on top of the power law, but the data slightly prefer two Gaussians.
A model with two peaks is preferred over one that only includes a smoothed power law by a Bayes factor of $\ln B = 2.0$. 
We assume a fixed distribution of stellar companions: a normal distribution with mean $1\,\Msun$ and width $0.5\, \Msun$ truncated between $(0.3, 2.5)\,\Msun$.

We model the eccentricity and period distributions by power laws in $e$ and the logarithm of $P$:
\begin{equation}
    \frac{\dd N}{\dd\log_{10} P} \propto P^{k}, \qquad p(e) \propto e^{\eta},
    \label{eq:pe}
\end{equation}
with bounds $10 \leq P \leq 10^4$\,d and $e < 0.95$, for which $k = 0$ is log-uniform in $P$, $\eta = 0$ uniform in $e$, and $\eta = 1$ a thermal eccentricity distribution.
The full model $\pi(\theta| \Lambda)$ is thus 
\begin{equation}
    \pi(\theta| \Lambda) = \mathrm{PL2P}(m_\mathrm{BH} |\Lambda_m) p(e|\eta) p(P| k)
\end{equation}

\subsection{Data}
We use the confident dormant BHs listed in Table~1 of \citet{gaiaBHDR4}. Of these we only retain those that have a valid astrometric orbit (i.e., an \texttt{Orbital} or \texttt{AstroSpectroSB1} solution). This excludes \gaia BH4, the shortest-period BH in the sample that was identified by radial velocities alone as a single-lined spectroscopic binary. We also exclude \gaia BH21 as its companion is a white dwarf, whose selection we do not model. 

There are 28 additional BH candidates in \citet{gaiaBHDR4} that are neither confirmed nor ruled out.
Most of the ambiguity is caused by the $m_\mathrm{BH} > 2 m_\star$ condition in Section~\ref{sec:selection}. 
We account for this condition in our selection function, so excluding these candidates does not bias our inferred distribution, though it may add statistical uncertainty.
If spectroscopic follow-up of these candidates were to occur, they could be included in future population studies, provided the initial \gaia selection function is modified appropriately and either all candidates are followed up or non-BH candidates are modeled simultaneously~\citep{2026ApJ..1008..206E}.

For each BH, we use the error intervals reported in Table~1 of \citet{gaiaBHDR4} to generate 4000 posterior samples from a normal distribution for $P$ and $e$ and a split normal distribution for $m_\mathrm{BH}$, assuming flat priors. This means that we do not account for degeneracies between estimates of these parameters, but we have also verified that our results do not change with fully correlated posteriors by redoing the analysis with joint posteriors sampled using \texttt{harv}~\citep{Price-Whelan+2026:2026arXiv261135085P_harv}. 

\subsection{Selection Function}
\label{sec:selection}
The BHs in \gaia DR4 were found by the non-single-star pipeline~\citep{Arenou+2026:2026arXiv261204623A}. After deciding on an input list, every source is fit with an orbital model, an acceleration model, and a single-star model. An orbit is published only if the photocenter semi-major axis and parallax errors meet the criteria $a_0/\sigma_{a_0} > 5$ and $\varpi/\sigma_\varpi > \max[7,\ 700\,P^{-2/3}]$ along with cuts on the eccentricity error and number of visibility periods. Of these orbits, \citet{gaiaBHDR4} only retain orbits with astrometric mass function $f_M > 2 \, \Msun$, and $m_\mathrm{BH} > 2 \, m_\star$. Using \texttt{gaiamock}~\citep{El-Badry+2024:2024OJAp....7E.100E}, we emulate this cascade on a set of injections to estimate sensitivity. Further details of the injections are given in Appendix~\ref{app:sensitivity}. The sensitivity is a strong function of period, peaking at ${\sim}10^3\,\mathrm{d}$, and a weak function of the eccentricity and mass.

\section{Results}
\label{sec:results}
We describe our results in the following subsections. We quote the medians and the 90\% credible regions throughout. While we concentrate on the measured shapes of the distributions, we are also able to calculate the abundance of BHs in the Galaxy. Under the fiducial model considered in the next subsections, we infer $N = 3900^{+1600}_{-1200}$ BHs  on $10$--$10^4$\,d orbits. However, this number is sensitive to modeling choices both in the source population as well as the selection function, and should be regarded as indicative.

\begin{figure}[!t]
    \centering
    \includegraphics[width=\linewidth]{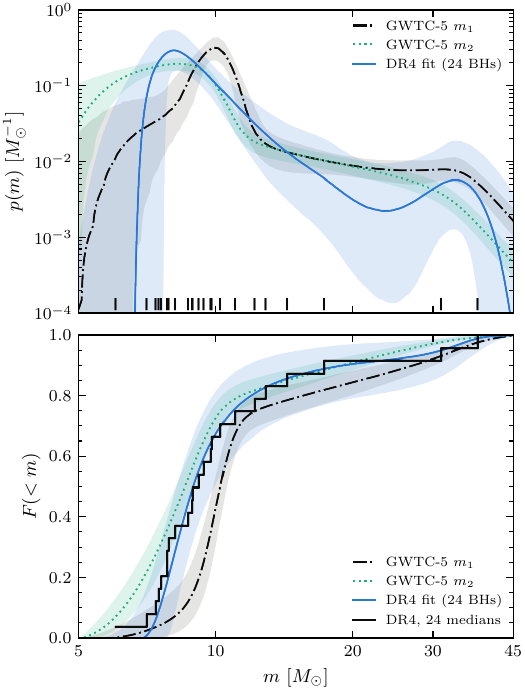}
    \caption{Inferred black hole mass distributions for \gaia DR4 astrometric binaries (\textit{blue solid lines}) and LVK binary black holes observed in GWs (\textit{black dot-dashed and green dotted lines}). The top panel shows probability distributions while cumulative distribution functions are shown in the bottom panel. Median observed black hole masses in \gaia DR4 are shown as black ticks on the top panel and as a black cumulative histogram on the bottom panel.
    Shaded bands are 90\% credible intervals and central lines are the median inferred probability distribution.}
    \label{fig:mass}
\end{figure}

\begin{figure*}
    \centering
     \includegraphics[width=\linewidth]{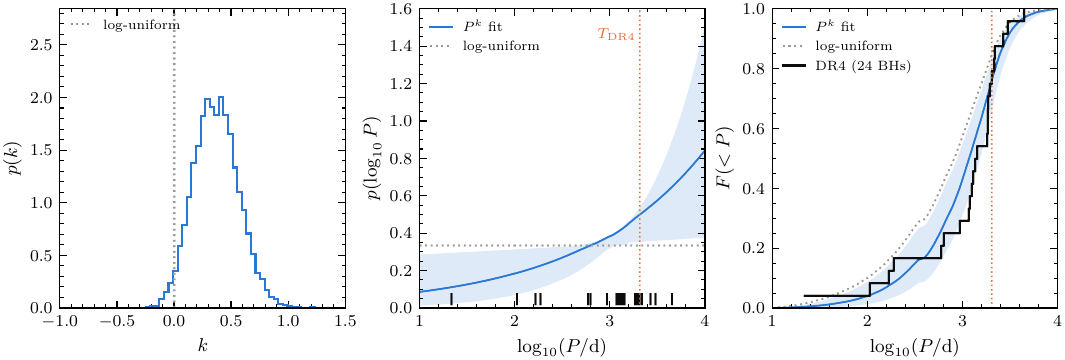}   \includegraphics[width=\linewidth]{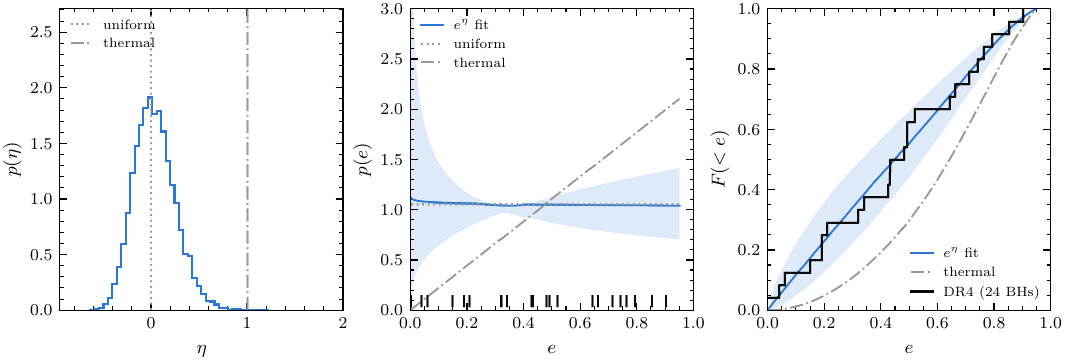}

    \caption{The period (\textit{top row}) and eccentricity (\textit{bottom row}) distributions of \gaia's BHs. The period distribution rises in $\log P$, whereas the eccentricity distribution is uniform. In each row, the left panel shows the posterior distribution on the power-law spectral index that parameterizes the population. The middle panel shows the inferred distributions along with median values from detections marked on the horizontal axis. The right panel shows the cumulative distribution of the detected values predicted by the fit against the actual values.}
    \label{fig:period}
\end{figure*}
We present the inferred population of \gaia BH binaries and compare it to the BBH population observed in GWs when possible.

\subsection{Black Hole Mass Distributions}

We show the inferred mass distribution of \gaia BHs in Figure~\ref{fig:mass}. 
After a potentially sharp turn-on at low masses, it exhibits a defined peak at $8.0^{+0.8}_{-0.9}\,\Msun$ and then decays by more than two orders of magnitude (power law spectral index $\alpha = 6.9^{+4.4}_{-4.3}$) before peaking again at $\mu_2 = 35^{+9}_{-11}\,\Msun$. Only two detected BHs (\gaia BH3 and \gaia BH15) lie in this second peak, making its location and width poorly constrained. 
We find a striking similarity between the mass distributions of the \gaia and LVK BH populations. 
In particular, the relative heights of the $\sim10\,\Msun$ and $\sim35\,\Msun$ regions agree between the two populations.

The \gaia and LVK mass distributions primarily differ in the location of their global maximum: the LVK primary BH mass distribution's peak ($9.8^{+0.6}_{-0.2}\,\Msun$) is at larger masses than the \gaia mass distribution's peak to $99.9\%$ credibility. 
This difference persists even when the two populations are inferred using the same model.
However, the \textit{secondary} (i.e. less massive) mass distribution of LVK BBHs exhibits a peak at $8.3^{+0.6}_{-1.5}\,\Msun$, which is consistent with the \gaia distribution's peak. 

There is a dearth of detections around $m_\mathrm{BH}{\sim} 20\,\Msun$, which might indicate a gap in that region. We have checked that allowing for a gap in the mass distribution in that region does not improve the fit; the steep decline above the global peak is enough to account for the dearth of detections.

The method described in Section~\ref{sec:methods} accounts for the \gaia and LVK selection functions and results in intrinsic, astrophysical distributions.
Thus, the similarities and differences in the two mass distributions are caused by physical processes rather than observational biases. The similarity between the two populations is surprising, as astrometric binaries and merging BBHs have different binary initial conditions and are therefore expected to experience different binary interactions, resulting in differing evolutionary histories. When originating from isolated binary evolution, \gaia BHs are expected to form from highly unequal mass ratio systems and undergo at most one instance of mass transfer \citep[e.g.,][]{Breivik+2017:2017ApJ...850L..13B, Chawla+2022:2022ApJ...931..107C, Yamaguchi+2018:2018ApJ...861...21Y, Shikauchi+2022:2022ApJ...928...13S,Wagg+2026:underworldI}, which may be highly non-conservative Jeans-mode mass transfer \citep{Olejak+2026:2026ApJ..1006...13O, Mapelli+2026:2026A&A...713A..58M}. In contrast, GW merger progenitor binaries can have more equal mass ratios and their formation channels are more complex, often involving multiple instances of mass transfer and two core-collapse events \citep[e.g.,][]{Broekgaarden+2022, vanSon+2022:2022ApJ...940..184V}. Furthermore, it is likely that the progenitors of BBH mergers originate in different environments, including dynamical assembly in clusters, and probe a wide range of metallicity given their cosmological distances and potentially long inspiral times. Given these differences in their formation and host environments, the similarity between the two populations is unexpected. We discuss possible explanations in Section~\ref{sec:discussion}.

\subsection{Period Distribution}
We show our inference of the period distribution in the upper panel of Figure~\ref{fig:period}. We infer the spectral index $k = 0.36^{+0.34}_{-0.30}$, implying an increasing trend in $\dv{N}{\log_{10} P}$ at $98    \%$ credibility.
The period distribution of \gaia BHs is consistent with that of neutron star (NS)--luminous companion binaries ($k=0.25_{-0.34}^{+0.27}$; \citealt{2026arXiv261000454S}) and white dwarf (WD)--luminous companion binaries ($k=0.555 \pm 0.048$; \citealt{2026arXiv260935999Y}).\footnote{Published NS-- and WD--luminous companion spectral indices are quoted at the 68\% credible level, whereas we quote 90\% credible intervals for our BH--luminous companion binaries.} 

Of the three parameters considered here, the selection function for BH--luminous companion binaries in \gaia depends most sensitively on the period, making our hierarchical inference framework necessary for understanding the intrinsic period distribution.

\subsection{Eccentricity Distribution}
\label{sec:eccentricity}
The lower panel in Figure~\ref{fig:period} shows our inferred eccentricity distribution. The posterior of the power-law index $\eta$ peaks at $\eta = 0$, corresponding to a uniform distribution.
A thermal distribution (i.e. $\eta  = 1$ such that $p(e) \propto e$) is excluded from the posterior at $>99.9$\% credibility.

Unlike the periods, the eccentricities of other compact-object binaries in \gaia are distributed differently from BHs. WD--luminous companion binaries have low eccentricities with a peak at $e = 0.046 \pm 0.001$ \citep{2026arXiv260935999Y}, and those of NS--luminous companion binaries follow a broad hump near $e \approx 0.55$ with little support for circular orbits \citep{2026arXiv261000454S}. While we do not plot this here, we also found the data are inconsistent with a Rayleigh distribution of eccentricities, i.e., $p(e) \propto (e/\sigma_e) \exp[-e^2 / (2 \sigma_e^2) ]$. In particular, the value of $\sigma_e = 0.3$ that describes stellar binaries inwards of a few AU~\citep{2025ApJ...982L..34W} is excluded at $99\%$ credibility. 

\begin{figure}
    \centering
    \includegraphics[width=0.9\linewidth]{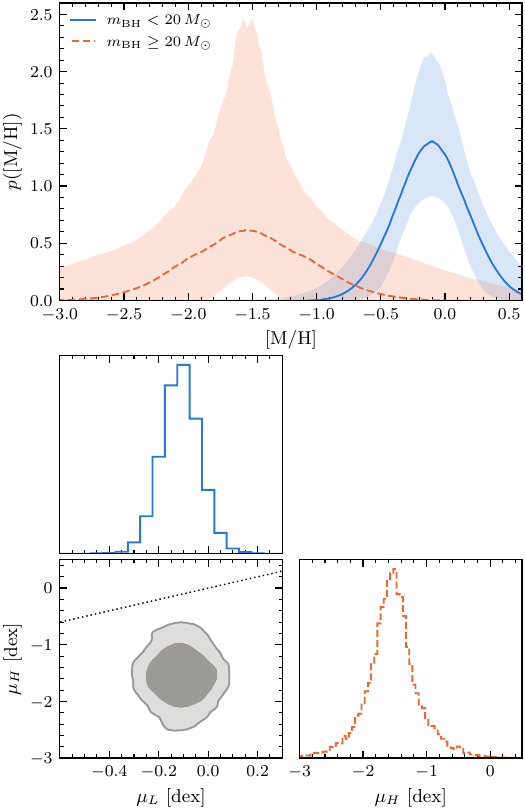}    
    \caption{\textit{Top:} inferred companion star metallicity [M/H] distribution for binaries with black hole masses of $m_{\rm BH}>20\,\Msun$ (\textit{orange dashed}) and $m_{\rm BH}\leq20\,\Msun$ (\textit{blue solid}). 
    \textit{Bottom:} posteriors on the mean metallicity of each mass sample.
    The diagonal black dotted line indicates equal values for the mean metallicity and is excluded by the joint posterior, indicating that systems with higher mass BHs have lower metallicities.
    }
    \label{fig:metallicity}
\end{figure}
\subsection{Metallicity Distribution}
We consider a version of the population inference that simultaneously models the metallicity [M/H] distribution of luminous companions to the observed \gaia BHs. We use the metallicities reported in Table 1 of \citet{gaiaBHDR4}, which represent the mean abundance of elements heavier than hydrogen and helium relative to the Sun. The table does not quote an error, but we assume 0.2 dex typical of \gaia XP spectra~\citep{2023A&A...674A..27A,2023ApJS..267....8A} and have verified increasing the error does not significantly change the conclusions.
We model the metallicities as normal distributions in two BH mass bins: $m_\mathrm{BH} > 20\,\Msun$ and $m_\mathrm{BH} < 20\,\Msun$.
This two-binned approach is a first step towards a more general mass-dependent metallicity distribution and does not necessarily reflect our beliefs on the true form of the BH mass-metallicity relation.
There are only two BHs with $m_\mathrm{BH} > 20\,\Msun$ in the sample, but their metallicities appear distinct from the bulk of the $m_\mathrm{BH} < 20\,\Msun$ BHs. 

In Figure~\ref{fig:metallicity}, we show that even when accounting for small-sample uncertainty, the lower mass range has a higher mean metallicity to $99.7\%$ credibility. 
This means that the two BHs with $m_\mathrm{BH} > 20\,\Msun$ are drawn from a different metallicity distribution than the rest of the sample and suggests a potential mass--metallicity correlation in Milky Way BHs. 

\section{Discussion}
\label{sec:discussion}

\subsection{Implications of our inferred mass distribution}
The \gaia BHs have a similar mass distribution to that of BHs in merging binaries, with a global peak between $8-10\,\Msun$ followed by a steep decline and a marginal peak at ${\sim}35 \,\Msun$. Despite small differences in the exact locations of each peak, the relative heights of the peaks match within their 90\% credible regions.

Even this broad agreement is noteworthy.
Observation with \gaia requires BH companions that are still luminous and thus low-mass due to lifetime arguments, while merging BBHs require that \emph{both} stars are massive enough to form a BH. Beyond this, the \gaia selection is such that orbits with AU-scale separations are favored, suggesting at most one Roche-lobe overflow interaction initiated by the BH progenitor or a small degree of dynamical hardening \citep[e.g.][]{Breivik+2017:2017ApJ...850L..13B, DiCarlo+2024:2024ApJ...965...22D}.\footnote{Since dynamical exchanges preferentially kick out the less massive component in the system, \gaia BHs must not undergo several dynamical interactions since this would bring the mass ratio closer to unity.} Conversely, merging BBHs must necessarily interact at closer separations such that they merge in a Hubble time, usually through two or more Roche-lobe overflow events or through significant dynamical processing \citep{Mandel+2022:2022PhR...955....1M, Breivik+2026:2026enap....3..570B}. There is thus no a priori reason that the two populations should produce BHs from a roughly similar mass function. Given the vast difference between the formation requirements of BHs discovered by \gaia and LVK, the similarity in their mass distributions suggests that BH masses are driven primarily by stellar composition, stellar interior processes, and the physics of core collapse, with binary mass exchange or hierarchical mergers playing a sub-dominant role in the overall distribution.

The populations do differ at the global peak of the mass spectrum. The \gaia mass distribution peaks below the primary mass ($m_1$) distribution from LVK, but is consistent with the secondaries ($m_2$). The offset is not set by the specific choice of mass model, since comparison with other mass models in Appendix~\ref{app:comparison} yields qualitatively similar results. The \gaia selection function is also unlikely to cause this discrepancy, since the selection against masses is flat above ${\sim}6\,\Msun$. The simplest explanation is how BH masses are labeled---by definition, the primary is heavier than the secondary ($m_1>m_2$) so $p(m_1)$ will always place a peak to the right of $p(m_2)$. A comparison with a model that enforces a common distribution of primary and secondary BBH masses and factors out the $m_1>m_2$ condition~\citep{2026ApJ..1001L..40F} yields peak locations that agree (see Figure~\ref{fig:subpop m1}).
While this may be a simple labeling effect, it may also point to the possibility that secondary BHs tend to share a more similar evolutionary pathway to \gaia BHs.

The broad agreement in the BH mass functions further suggests that most detected BHs are expected to be the direct descendants of stars, rather than hierarchical mergers of BHs. For instance, the contribution of repeated mergers to the LVK population is estimated to be a few percent~\citep[e.g.,][]{2026ApJ..1001L..40F, 2026ApJ...999L..30V}, whereas \citet{Naoz:2025yji} estimate that at most a few percent of \gaia BHs could be the product of a previous BH merger in triple systems. Additionally, the majority of \gaia BHs formed dynamically are expected to be ejected from their cluster hosts due to the generally low escape speeds of the clusters (\citealt{DiCarlo+2024:2024ApJ...965...22D, MarinPina+2026:2026arXiv261018601M}, though see also \citealt{MarinPina+2026:2026A&A...712A.161M}). This suggests that the relative rate of $\sim10\,\Msun$ and $\sim\,35\,\Msun$ BHs is not driven by hierarchical mergers, in agreement with \cite{2026ApJ..1001L..40F}. 

Mass exchange in binary systems could also significantly alter the BH mass distribution, but only in the case of BBH mergers discovered by the LVK since the very asymmetric masses in the \gaia BH binaries suggest that the stellar companions cannot have accreted significantly. In BBH merger progenitors, stable mass transfer during the first phase of mass exchange can lead to mass ratio reversals (MRRs) where the initially less massive star accretes enough mass from its companion that it produces the more massive BH in the BBH merger~\citep{2022ApJ...933...86Z,2022ApJ...938...45B}. This produces multiple peaks in the BH mass function where non-MRR BBHs are distributed with lower masses than MRR BBHs~\citep{Chen+2026:2026ApJ..1009..162C, Smith+2026:2026arXiv260521580S, Maclean+2026:2026arXiv260628506M} and could produce both asymmetric BBH mergers \citep{Xu+2026:2026arXiv260905128X} and BBH mergers where the more massive BH is spinning more than the less massive BH \citep{Xu+2026:2026NatAs.tmp..231X, Hu+2026:2026ApJ..1009L...5H}. However, the occurrence of MRR is restricted to progenitor binaries with close separations where mass transfer from main-sequence donors can dominate the production of MRR binaries \citep[e.g.][]{Chen+2026:2026ApJ..1009..162C, Briel+2026:2026A&A...710A.379B}.

The absence of MRR and low rates of hierarchical mergers in the formation of \gaia BHs thus offer a potential lever arm in disentangling which binaries discovered by LVK are the products of MRR or hierarchical mergers. For example, while young massive clusters can produce BHs in the lower-mass peak via hierarchical mergers that have distinct mass ratio correlations with primary mass \citep{Ye+2026:2026ApJ...997..267Y}, BH binaries formed in these populations are unlikely to be resolved by \gaia \citep{Schiebelbein-Zwack+2026:2026ApJ..1011..153S}. Similarly, since MRR can introduce features in the lower-mass BH peak with mass ratios of $\approx0.7$ \citep{Smith+2026:2026arXiv260521580S, Maclean+2026:2026arXiv260628506M}, future comparisons between \gaia BHs and subpopulations in the $\sim10\,\Msun$ peak may prove to be particularly illuminating.

Between the purported peaks, the \gaia BH mass distribution falls rapidly due to a dearth of BHs with masses $\sim20\,\Msun$. While this feature is not yet highly significant, the contrast with the many LVK BBH events in this mass range is suggestive. Features in the detected merging BBH population have been connected to the core-compactness seen in studies of supernova explodability \citep[e.g.][]{Schneider+2023:2023ApJ...950L...9S,  Maltsev+2025:2025AA...700A..20M, Willcox+2026:2026A&A...714A.314W}. These features arise from differences in the core structure of the collapsing star which depend strongly on the previous binary interaction history of the stellar progenitor \citep{Schneider+2024:2024A&A...686A..45S, Laplace+2025:2025A&A...695A..71L}, ultimately resulting in so-called islands of explodability where the probability of explosion versus implosion is not a monotonic function of stellar progenitor mass at the zero age main sequence or even at core collapse \citep[e.g.][]{Sukhbold+2014:2014ApJ...783...10S,Sukhbold+2016:2016ApJ...821...38S, Sukhbold+2020:2020MNRAS.492.2578S, Patton+2020:2020MNRAS.499.2803P}. Capturing the rich combination of physics that drives whether stellar core collapse leads to successful supernova explosions or not requires multi-dimensional modeling that couples to the wide variety of stellar progenitors including post-binary-interaction stripped stars \citep[e.g.][]{Vartanyan+2021:2021ApJ...916L...5V, Janka+2024:2024Ap&SS.369...80J, Burrows+2024:2024ApJ...963...63B, Burrows+2025:2025ApJ...987..164B}. As future BH discoveries are reported by \gaia, the relative abundance of BHs with masses between ${\sim}10$--$30\,\Msun$ may prove to be especially illuminating for stellar evolution and core collapse modeling.

A key window into the formation of \gaia BHs, and stellar-mass BHs in general, is the measured metallicities and chemical abundances of the stellar companions to each BH \citep{gaiaBHDR4}, which provide critical calibration points for metallicity-specific stellar evolution modeling. The large spread in the measured metallicities of the \gaia BHs from $-2 \lesssim[\rm{M/H}]\lesssim 0.3$ and broad agreement in the BH mass distributions suggest that \gaia is sampling from a metallicity distribution that spans a similar range to the merging BBHs LVK can probe. It is particularly interesting that the population of \gaia BHs appears to follow a correlation between mass and metallicity.

The metallicity-specific star formation rate over cosmic time is highly uncertain \citep[e.g.][]{Chruslinska+2021:2021MNRAS.508.4994C}. Despite these large uncertainties, models suggest that the locations of features in the merging BBH mass distribution are invariant to these uncertainties \citep{vanSon+2023:2023ApJ...948..105V}. This suggests that refinements to catalogs of BHs discovered by both \gaia and LVK may play an instrumental role in understanding how metallicity shapes BH masses. As discussed in Section~\ref{sec:results}, \gaia BHs with masses in excess of $20\,\Msun$ (BH3 and BH15) have companions with lower metallicities than their lower-mass BH counterparts. This dichotomy is particularly interesting since each BH has a non-disk-like orbit in the Galaxy, with BH3 being localized to the ED-2 stellar stream \citep{Balbinot+2024:2024A&A...687L...3B} and BH15 being localized to the Gaia-Sausage-Enceladus accreted population \citep{Wagg+2026:inprep}.

\subsection{Implications of our inferred period and eccentricity distributions}
\label{sec:discussion_p_e}

The period and eccentricity distributions of simulated \gaia BHs are shaped significantly by the binary or dynamical interactions that the BH progenitor experiences. Since \gaia is primarily sensitive to highly-asymmetric-mass-ratio binaries, formation in isolated binaries is driven by the observed binary period: at the widest periods, the BH can form without overflowing its Roche lobe \citep[][]{El-Badry+2024:2024OJAp....7E..38E,Iorio+2024:2024A&A...690A.144I}, while periods of hundreds of days can be formed via highly non-conservative Jeans-mode stable mass loss \citep[e.g.][]{Olejak+2026:2026ApJ..1006...13O,Mapelli+2026:2026A&A...713A..58M}, and the shortest period binaries are formed via common envelope evolution \citep[e.g.][]{Breivik+2017:2017ApJ...850L..13B,Yamaguchi+2018:2018ApJ...861...21Y, Shikauchi+2022:2022ApJ...928...13S, Chawla+2022:2022ApJ...931..107C}, unless the common envelope ejection efficiency is unusually large \citep[e.g.][]{El-Badry+2023:2023MNRAS.518.1057E_GaiaBH1}. This can lead to a dearth of systems with orbital periods from tens to hundreds of days in both the underlying and \gaia-detectable population \citep{Chawla+2026:2026ApJ..1007..170C, Wagg+2026:underworldI}.

Since mass transfer in binary-star systems is assumed to circularize the binary on extremely short timescales, the eccentricity imprinted into any dormant BH binary is due to the effect of supernova natal kicks and mass loss \citep{Breivik+2017:2017ApJ...850L..13B,Vigna-Gomez+2024:2024PhRvL.132s1403V, Vigna-Gomez+2025:2025A&A...701L...3V}. These kicks produce present-day dormant BH binaries with broad eccentricity distributions that scale strongly with the strength of the kick, where BHs formed from direct stellar collapse have negligible kicks and maintain circular orbits \citep{Mapelli+2026:2026A&A...713A..58M}. Several simulated isolated binary populations show a peak near $e\sim0$ due to stellar companions that have either filled their Roche lobes or tidally circularized, but these are also accompanied by a subset of the population having eccentricities with distributions that are approximately uniform or thermal depending on the kicks applied \citep[e.g.][]{Breivik+2017:2017ApJ...850L..13B,Chawla+2022:2022ApJ...931..107C,Mapelli+2026:2026A&A...713A..58M}.

The dynamical production of \gaia BHs is particularly interesting given the localization of \gaia\ BH3 to the ED-2 stellar stream \citep{Balbinot+2024:2024A&A...687L...3B}, suggesting that dynamical encounters play a significant role in at least a subset of the \gaia BHs \citep{2024A&A...688L...2M,MarinPina+2026:2026A&A...712A.161M}. A key distinction between \gaia BHs and merging BBHs observed by the LVK is the collection of cluster properties which lead to the formation of each type of binary. Simulations suggest that lower-mass clusters ($\sim3\times10^2-5\times10^3\,\Msun$) produce \gaia BHs at prodigious rates~\citep{DiCarlo+2024:2024ApJ...965...22D, MarinPina+2026:2026arXiv261018601M}, while more massive clusters ($\gtrsim10^5\,\Msun$) produce wide BH binaries but with stellar companions that are too dim to be detected by \gaia in significant numbers~\citep{Schiebelbein-Zwack+2026:2026ApJ..1011..153S}. In either case, however, the orbital period distributions of dynamically-assembled \gaia BH binaries are driven by dynamical encounters which harden the binary or dynamical exchanges which kick out the lowest mass component in the interaction \citep{Heggie+1975:1975MNRAS.173..729H, Hills+1975:1975AJ.....80..809H}. 

\citet{Nagarajan+2025:2025PASP..137d4202N} analyzed predictions from \cite{DiCarlo+2024:2024ApJ...965...22D} and \cite{Chawla+2022:2022ApJ...931..107C} with \texttt{gaiamock} to show that the recovered orbital periods from dynamically-formed BHs are roughly distributed log-uniformly from hundreds to thousands of days while isolated binaries produce a dearth of binaries in this period range. More recent simulations of \gaia BHs formed in clusters suggest different period distributions: \cite{Schiebelbein-Zwack+2026:2026ApJ..1011..153S} predicts a period distribution that peaks near $1\,\rm{day}$; however, \cite{MarinPina+2026:2026arXiv261018601M} showed that suppressing the strength of natal kicks can produce a bimodal period distribution with a peak near $1\,\rm{day}$, a valley near $10\,\rm{days}$ and a rise up to another peak at $10^7\,\rm{days}$. \cite{pina2026evidenceclusterdynamicaleffectsformation} performed a similar analysis where \gaia BHs formed in isolated binaries and clusters were analyzed with \texttt{gaiamock} and found that roughly half of the detected BHs in DR4 are consistent with dynamical formation. Future discoveries of \gaia BHs with large orbital periods will play a significant role in understanding the relative contribution of each formation environment as well as the interplay of natal kick strengths.

The eccentricity distributions predicted from cluster simulations also vary across studies. For example, \cite{DiCarlo+2024:2024ApJ...965...22D} and \cite{Schiebelbein-Zwack+2026:2026ApJ..1011..153S} predict a broad, near-uniform eccentricity distribution while \cite{MarinPina+2026:2026arXiv261018601M} predicts a bimodal eccentricity distribution with a peak near $e\sim0$, and a near-thermal component that rises toward unity, similar to eccentricity distributions predicted from isolated binary formation with strong natal kicks~\citep{Mapelli+2026:2026A&A...713A..58M}. However, if natal kick strengths are suppressed, both \cite{Mapelli+2026:2026A&A...713A..58M} and \cite{MarinPina+2026:2026arXiv261018601M} predict an eccentricity distribution more consistent with a uniform distribution for the non-circular binaries.

{\gaia BHs can also be produced in hierarchical triples, where an inner BH binary merges and the remnant BH receives a GW recoil kick that reshapes the orbit of a distant stellar tertiary \citep{Naoz:2025yji}. In this case, $\sim13\%$ of systems remain bound after the kick that forms the BH, with $\sim8\%$ forming \gaia BH-like systems that have orbital periods $<10\,\rm{yr}$, average separations of $\sim7\,\rm{AU}$, and average eccentricities of $e\sim0.6$. Since the BH is the product of a merger, these systems are predicted to host massive BHs ($\gtrsim18\,\Msun$ for the assumed $9-100\,\Msun$ progenitors), comparable to \gaia BH3. \cite{Naoz:2025yji} estimates that this channel could produce $\sim1-10\%$ of \gaia BH-like systems in the Milky Way, and so is unlikely to dominate the features in the period or eccentricity distribution.}

\section{Conclusion}
\label{sec:conclusion}

In this work we applied a hierarchical Bayesian inference pipeline to analyze the population of BHs discovered by \gaia, accounting for selection biases, to infer the properties of the intrinsic population of Galactic BH binaries with stellar companions. The mass distribution of our best-fit population model shows a striking resemblance to the mass distribution inferred in the latest population analysis of GW mergers observed by the LVK \citep{2026arXiv260527226T}. This suggests that the masses of BHs are primarily shaped by a shared stellar origin rather than by processes involving binary mass transfer or hierarchical mergers.

Our population model suggests a power-law orbital period distribution that favors longer orbital periods than a flat-in-log distribution. We also find a preference for a uniform eccentricity distribution. Similar to \cite{pina2026evidenceclusterdynamicaleffectsformation}, we do not identify a particular formation channel that consistently produces BHs with the properties of the \gaia BH population. In particular, the dearth of orbital periods predicted by common envelope evolution in isolated binaries is not favored. Similarly, the near-thermal eccentricity distributions that arise from strong BH natal kicks are also not well supported by our model. 

Finally, we find a correlation between BH mass and metallicity where BHs with $M \geq 20\,\Msun$ and BHs with $M<20\,\Msun$ prefer metallicity distributions that center on $[\rm{M/H}]\simeq-1.55$ and $[\rm{M/H}]\simeq-0.15$, respectively. This is particularly interesting given the localization of the high-mass binaries to the ED-2 stream (BH3) and Gaia-Sausage-Enceladus (BH15), while the lower-mass BHs are located deep in the Galactic disk \citep{Wagg+2026:inprep}.

In the coming decades, \gaia and LVK will be complemented by observations of local-Universe BH binaries with millihertz- or decihertz-scale orbital frequencies, which may help to bridge the gap between the distant LVK BBH mergers and the Galactic \gaia BHs. BH binaries discovered by space-based GW detectors like LISA \citep{Amaro-Seoane+2017:2017arXiv170200786A} or DECIGO may be characterized by their masses, frequencies, and eccentricities \citep[e.g.][]{Nelemans+2001,Breivik+2016, Nishizawa+2016, Sesana+2020}, locations within the Galaxy or its globular clusters \citep{Kremer+2018, Kremer+2019:2019PhRvD..99f3003K}, or a combination of the two \citep{Wagg+2026:underworldII, Baasch+2026:2026arXiv261202627B}.

\section*{Acknowledgements}
We thank Adrian Price-Whelan, Reed Essick, Sebastiano von Fellenberg, and Andy Casey for useful discussions and Sanskriti Chitransh for motivation. 
AV is supported by the AI in Science Fellowship, a program of Schmidt Sciences.
KB is supported by the Falco DeBenedetti Early Career Professorship. 
MF acknowledges support from the Natural Sciences and Engineering Research Council of Canada (NSERC) under grant RGPIN-2023-05511 and the Ontario Early Researcher Award.
MZ gratefully acknowledges funding from the Brinson Foundation in support of astrophysics research at the Adler Planetarium. We acknowledge the use of Claude Opus 5.5 for writing code and generating plotting scripts. We are grateful for the support of the University of Chicago’s Research Computing Center for assistance with the calculations carried out in this work.

This material is based upon work supported by NSF's LIGO Laboratory which is a major facility fully funded by the National Science Foundation.
This work has made use of data from the European Space Agency (ESA) mission
{\it Gaia} (\url{https://www.cosmos.esa.int/gaia}), processed by the {\it Gaia}
Data Processing and Analysis Consortium (DPAC,
\url{https://www.cosmos.esa.int/web/gaia/dpac/consortium}). Funding for the DPAC
has been provided by national institutions, in particular the institutions
participating in the {\it Gaia} Multilateral Agreement.

\appendix

\section{Selection function}
    
We draw $N_\mathrm{inj} = 10^7$ BH--star binaries from a reference distribution $q(\theta)$, log-uniform in $m_\mathrm{BH}$ over 3--60\,\Msun and in $P$ over $1$--$10^5$\,d, uniform in $e < 0.95$, with isotropic orientations. We sample the Milky Way’s star formation using the \cogsworth implementation of the \citet{2015MNRAS.449.3479S} model. This model includes both the thin and the thick disk and produces a steady-state distribution of the Milky Way using an extended distribution function method. \cogsworth supplements this model with the metallicity-radius-time relation from \citet{Frankel+2018}.
Each host is a single star whose mass is drawn, independent of all other parameters, from a normal distribution of mean $1.0\,\Msun$ and width $0.5\,\Msun$ truncated to $0.3$--$2.5\,\Msun$. This is meant to cover the range of hosts in \citet{gaiaBHDR4}. At fixed metallicity, we evolve the star to its age using prescriptions in \citet{Hurley+2000:2000MNRAS.315..543H} implemented in \texttt{COSMIC}~\citep{Breivik2020}. We calculate the apparent $G$ magnitude using the MIST bolometric corrections~\citep{Choi+2016:2016ApJ...823..102C, Dotter+2016} along with extinction following the Combined19~\citep{Bovy+2016} three-dimensional dust map \citep{Bayestar}. For each injection we simulate its DR4 epoch astrometry with \texttt{gaiamock} \citep{El-Badry+2024:2024OJAp....7E.100E}. We measure the noise per transit, $\sigma_\mathrm{AL}(G)$, on the DR4 epoch astrometry for $8.5 \times 10^5$ sources in 100 random sky regions. We fit the single-star five-parameter model and take the median quoted per-transit uncertainty times the unit weight error in bins of 0.1 mag over $10.5 \leq G \leq 21$. This agrees with \texttt{gaiamock}'s to within $-4$ to $+9$ percent at $13.5 < G < 20$, but is 1.1--2.4 times larger at $G > 20$.

We then emulate DR4's astrometric orbit~\citep{Arenou+2026:2026arXiv261204623A} as well as BH-specific~\citep{gaiaBHDR4} selection cuts with \texttt{gaiamock}. The detection fraction is defined as
\begin{equation}
    P(D|\Lambda) = \frac{1}{N_\mathrm{inj}} \sum_{j \in D} \frac{\pi(\theta_j|\Lambda)}{q(\theta_j)}.
    \label{eq:pdet}
\end{equation}

\label{app:sensitivity}
\begin{figure*}
    \centering
    \includegraphics[width=0.9\linewidth]{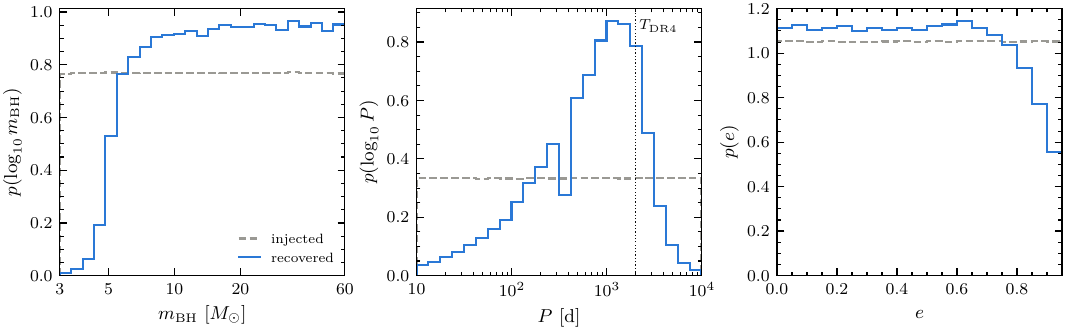}
    \caption{Normalized histograms of the injected (gray) and detected (blue) distributions used for our selection function. }
    \label{fig:selection}
\end{figure*}

In Figure~\ref{fig:selection}, we plot the normalized histograms of the injected and detected binaries in mass, period, and eccentricity. As is evident, the strongest selection is against period, while only low-mass and high-eccentricity orbits are selected against.

Since 4 BHs have the \texttt{AstroSpectroSB1} solution, we also estimate the impact of adding such a selection to the set mentioned above. If a source satisfies the $G_\mathrm{RVS} < 14$, we build a periodogram from the radial velocities. If the period calculated in this way matches the astrometric one, the astrometry and velocities are fitted jointly, and the solution is accepted under \citep[$K/\sigma_K \geq 3$ where K is the radial velocity semi-amplitude, astrometric and spectroscopic $K$ consistent within $5\sigma$, and significance cuts on $a_0$, $\varpi$ and the orbital elements;][]{Arenou+2026:2026arXiv261204623A}. For six of the seven \citep{gaiaBHDR4} Table~1 BHs with at least 12 valid RVS epochs, this reproduces the solution type.  At our fiducial population, this raises $P(D|\Lambda)$ 5--8\% at $G < 14$, mostly at long periods.

\section{Estimating the Likelihood}
\label{app:likelihood}

\begin{deluxetable}{llc}
\tablewidth{0pt}
\tablecaption{Hyperparameters of the fiducial model and their priors. $\mathcal{U}(a, b)$ is uniform between $a$ and $b$. \label{tab:priors}}
\tablehead{\colhead{Parameter} & \colhead{Description} & \colhead{Prior}}
\startdata
\multicolumn{3}{c}{Mass, Eq.~(\ref{eq:mass})} \\
\hline
$\alpha$ & power-law index & $\mathcal{U}(-4, 12)$ \\
$m_\mathrm{min}$ [$\Msun$] & onset of $S$ & $\mathcal{U}(3, 10)$ \\
$\delta_m$ [$\Msun$] & onset width & $\mathcal{U}(0.1, 10)$ \\
$\lambda$ & fraction in $\mathcal{N}_1 + \mathcal{N}_2$ & $\mathcal{U}(0, 1)$ \\
$\lambda_1$ & fraction of $\lambda$ in $\mathcal{N}_1$ & $\mathcal{U}(0, 1)$ \\
$\mu_1$ [$\Msun$] & mean of $\mathcal{N}_1$ & $\mathcal{U}(5, 20)$ \\
$\sigma_1$ [$\Msun$] & width of $\mathcal{N}_1$ & $\mathcal{U}(0.5, 5)$ \\
$\mu_2$ [$\Msun$] & mean of $\mathcal{N}_2$ & $\mathcal{U}(20, 45)$ \\
$\sigma_2$ [$\Msun$] & width of $\mathcal{N}_2$ & $\mathcal{U}(1, 10)$ \\
$m_\mathrm{max}$ [$\Msun$] & upper edge & $\mathcal{U}(30, 60)$ \\
\hline
\multicolumn{3}{c}{Orbits, Eq.~(\ref{eq:pe})} \\
\hline
$k$ & index of $\dd N/\dd\log_{10} P$ & $\mathcal{U}(-3, 3)$ \\
$\eta$ & index of $p(e)$ & $\mathcal{U}(-0.95, 5)$ \\
\enddata
\tablecomments{The mass distribution is normalised on $m_\mathrm{BH} \leq 60\,\Msun$, the range of the injections, and multiplied by $[1 + (m_\mathrm{BH}/m_\mathrm{max})^{50}]^{-1}$. The ranges of $\mu_1$ and $\mu_2$ enforce $\mu_1 < 20\,\Msun < \mu_2$. The total number $N$ is marginalised over a $1/N$ prior (Eq.~\ref{eq:likelihood}).}
\end{deluxetable}
To evaluate the integrals in Equation~\eqref{eq:likelihood}, we resort to Monte Carlo sums. Assuming $N_\mathrm{samp}=4000$ draws from the $i$'th event's posterior ($\theta_{i, j}$) obtained under the prior $\pi_i(\theta)$, we have
\begin{equation}
    \int p(d_i|\theta)\, p(\theta|\Lambda)\, \dd\theta \propto \frac{1}{S_i}\sum_{s=1}^{S_i} \frac{p(\theta_{i,s}|\Lambda)}{\pi_i(\theta_{i,s})}.
\end{equation}
For each BH we draw $m_\mathrm{BH}$ from a split normal whose 16th, 50th and 84th percentiles are those of Table~1 of \citet{gaiaBHDR4}, and $P$ and $e$ from normals, with a flat $\pi_i$.  The detection fraction $P(D|\Lambda)$ is a Monte Carlo sum over injections (Equation~\ref{eq:pdet}). To ensure that the variance of the Monte Carlo sums does not impact the likelihood significantly, we calculate the variance of the log-likelihood at every posterior sample~\citep{2022arXiv220400461E,2023MNRAS.526.3495T}, and find that no sample exceeds a variance of 0.18. 

We sample $\Lambda$ with the No-U-Turn Sampler \citep{2011arXiv1111.4246H} in \texttt{numpyro} \citep{2019arXiv191211554P, 2018arXiv181009538B} on \texttt{jax} \citep{Bradbury+2018}, with uniform priors listed in Table~\ref{tab:priors}.
We use 4 chains of 4000 draws after 2000 warm-up steps, yielding at least 2700 effective samples per hyperparameter.

\section{Comparison with other BBH mass models}
\label{app:comparison}
\begin{figure}
    \centering
    \includegraphics[width=.48\linewidth]{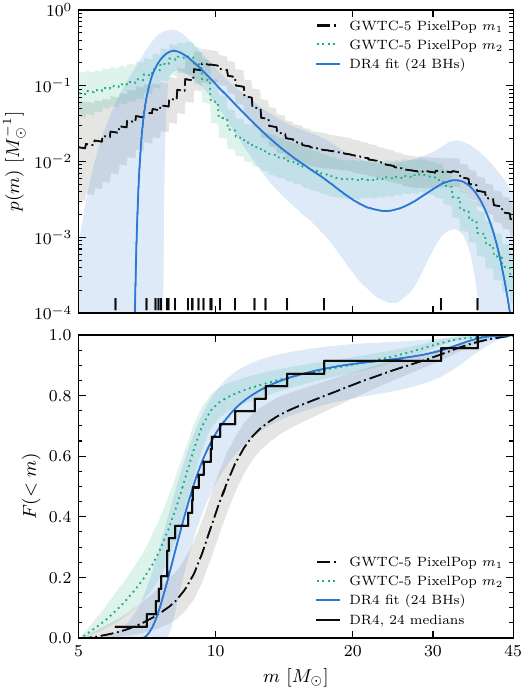}
    \includegraphics[width=.48\linewidth]{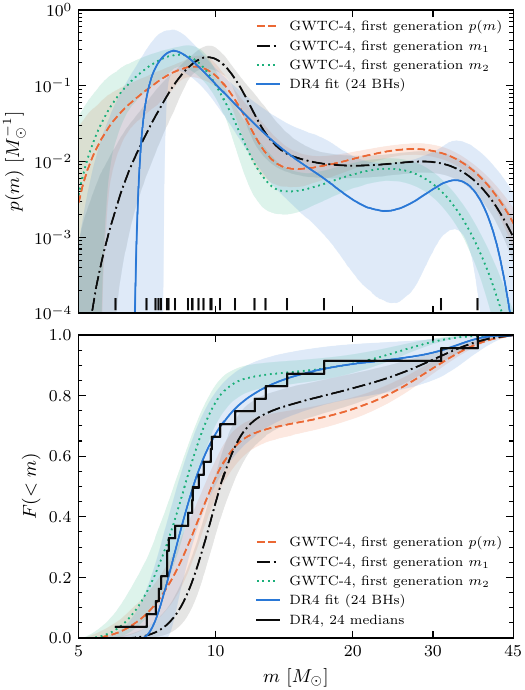}

    \caption{Similar to Figure~\ref{fig:mass}, but with a comparison to (\textit{left}) the weakly-parameterized \textsc{PixelPop} model for LVK BBHs and (\textit{right}) the primary, (\textit{black dot-dashed}), secondary (\textit{green dotted}) and component (\textit{orange dashed}) mass distributions of non-hierarchically-formed BBHs from \citet{2026ApJ..1001L..40F}.}
    \label{fig:subpop m1}
\end{figure}

The left column of Figure~\ref{fig:subpop m1} is similar to Figure~\ref{fig:mass} but with a comparison to \textsc{PixelPop}~\citep{2025PhRvD.111f3043H}, a weakly parameterized model with a different prior morphology than the one considered in the main text.
The different modeling assumptions between \textsc{PixelPop} and our strongly-parameterized model cannot account for the differences between the BBH primary mass distribution and the \gaia{} BH mass distribution.

The right column of Figure~\ref{fig:subpop m1} compares the \gaia BH mass distribution inferred in this work to the mass distribution of first-generation BBHs inferred from LVK data~\citep{2026ApJ..1001L..40F}. 
This mass distribution differs from the one shown in Figure~\ref{fig:mass} in three major ways.
Firstly, all three BBH distributions shown in the right panel only include BHs formed from stellar collapse; BHs formed from repeated mergers are separated based on their spins.
Secondly, the orange distribution ($p(m)$) identically models the primary and secondary mass distributions; both the heavier and lighter BH in the binary follow the mass distribution shown.
Finally, the pairing function---which encapsulates both the preference for equal-mass components in a BBH and the condition that primary masses are larger than secondary masses---is simultaneously modeled and its effects are removed from this distribution.
These three effects serve to bring the \gaia and LVK distributions into closer agreement at the $10\,\Msun$ peak at the expense of disagreement at the $35\,\Msun$ peak.
The latter two differences (identical modeling of primary and secondary masses and removal of pairing function) shift the entire distribution leftward compared to modeling the primary mass distribution alone, and the first difference (only including BHs from stellar collapse) makes the $35\,\Msun$ peak more prominent, as second-generation BHs tend to occupy the $m_1\sim20\,\Msun$ and $m_1\gtrsim 40\,\Msun$ regions.
The primary (black) and secondary (green) mass distributions in the right panel of Figure~\ref{fig:subpop m1} are derived from the orange distribution, with the pairing function effects included.

\bibliographystyle{aasjournal}
\bibliography{bibs/paper, bibs/software}{}

\end{document}